\documentclass[twocolumn,letterpaper]{IEEEAerospaceCLS}

\usepackage{xurl}
\usepackage[]{graphicx}
\usepackage[colorlinks=true, urlcolor=blue, linkcolor=black, citecolor=black]{hyperref}
\usepackage{booktabs}
\usepackage{xcolor}
\usepackage{tabularx}
\newcommand{\ignore}[1]{}
\newenvironment{casebox}{\begin{quote}\small\itshape}{\end{quote}}
\begin{document}
\title{Observability for Federated Systems of Systems: Lessons from a Space Domain Awareness Experiment}

\author{%
Jubilee Prasad Rao\\
R4C Tech\\
jubilee@r4c.tech\\
\thanks{\footnotesize \copyright~2027 IEEE. Personal use of this material is permitted. Permission from IEEE must be obtained for all other uses, in any current or future media, including reprinting/republishing this material for advertising or promotional purposes, creating new collective works, for resale or redistribution to servers or lists, or reuse of any copyrighted component of this work in other works.}
}

\maketitle

\thispagestyle{plain}
\pagestyle{plain}

\begin{abstract}

Federated systems of systems---assembled from independently developed services that exchange messages over a shared, schema-governed bus rather than procured as a single build---defeat conventional observability tooling: single-service health dashboards cannot attribute failures across vendor boundaries, static architecture documents drift from running code within days, and the data needed to assess federation health exists only as transient bus traffic. This paper reports on a year of building and operating observability and digital-thread tooling for Welder's Arc, a federated Protect-and-Defend space battle management experiment at the United States Space Force's Space Domain Awareness Tools, Applications, and Processing (SDA TAP) Lab, whose federation drew approximately one hundred contributing organizations across nine three-month cohorts. The paper describes four primary tools operated within the active federation---Arc Twin (a digital thread: a queryable model of requirements, services, organizations, topics, subsystems, and workflows), Arc Compliance (continuous schema conformance and service reliability monitoring), Arc Tracer (causal decision-chain reconstruction and data provenance from message-header parent references), and Arc Monitor (full-text retrieval over retained traffic)---together with supporting tools that completed the Suite's operational footprint. Rather than a tool inventory, the paper is organized around five operational lessons, each grounded in incidents and observations across the cohorts they ran against: models of record must be executable rather than descriptive; conformance must be monitored continuously rather than at checkpoints; the persistent record must be retrievable both structurally and by content; technical availability---including that of an AI assistant over the operational record---does not convert to operational use without explicitly planned operationalization; and federated-by-contract systems benefit from a shared orchestration substrate rather than leaving each vendor to reimplement state management, join semantics, fallback behavior, and test-mode handling. The lessons are specific to neither this federation nor the SDA domain, and should transfer to any organization assembling a system of systems on an event-driven architecture.
\end{abstract}


\tableofcontents

\section{Introduction}
\label{sec:intro}

During an exercise of a federated space domain awareness (SDA) experiment, a downstream response that the federation's contract expected within seconds arrived more than half an hour after its trigger. No vendor's dashboard showed a fault. Every service on the causal path reported itself healthy, because every service \emph{was} healthy by its own definition. The causal chain reconstructed after the fact from message-header parent references told a different story: one contributing service woke its cloud infrastructure on a multi-minute duty cycle rather than subscribing continuously to the bus---economical for the vendor, and incompatible with end-to-end latency expectations---an emergent, system-level failure that no per-service check could detect. The pattern was not isolated and multiple services had extended trigger-to-response lags (Section~\ref{sec:lesson3}).

The episode illustrates a general condition. In a federation---a system assembled from independently developed services contributed by many organizations under a shared event-driven contract---each participant operates and manages its own services, the operational and managerial independence that defines a system of systems~\cite{maier1998sos}. No single participant therefore owns the end-to-end truth, so the observability substrate must. Single-service health dashboards cannot attribute failures across vendor boundaries. Static architecture documents drift from running code within days of each onboarding event. The operational data needed to assess federation health exists only as transient message-bus traffic, with no persistent representation against which conformance, causality, or completeness can be reconstructed after the fact. The argument that Space Domain Awareness effectiveness is bounded by the data plane connecting sensors to decision nodes, rather than by sensor quality alone~\cite{gordon2025communications}, applies with particular force when the data plane is a federated message bus with many independently developed producers.

This paper is a retrospective on one year of building and operating observability tooling for one such federation: the Welder's Arc experiment at the United States Space Force's Space Domain Awareness Tools, Applications, and Processing (SDA TAP) Lab~\cite{sdataplab,furlich2024killchain}. The federated-by-contract pattern that Welder's Arc instantiated for SDA has been articulated in adjacent defense contexts: all-domain command and control~\cite{mitre2021c2allDomain} and coalition air and missile defense~\cite{mitre2024coalitionAMD}, and the gap motivating it is recognized in the Air University research on space battle management~\cite{dtic2020battlemgmtSpace}. Pratti, Bagchi, and Latif articulated the conceptual basis for end-to-end traceability in this kind of federation~\cite{pratti2025traceability}; the present paper is the implementation retrospective that complements that vision. Welder's Arc development concluded at the end of Cohort~9 in March 2026, and the SDA TAP Lab has since been reorganized as the BMC3I TAP Lab~\cite{bmc3itaplab}; the Arc Suite tooling described here continues as a standalone platform, applicable beyond the original federation context.

The \emph{Arc Suite} comprised four primary observability tools operated against the federation---Arc Twin (digital thread), Arc Compliance (conformance monitoring), Arc Tracer (decision-chain reconstruction), and Arc Monitor (full-text retrieval)---together with supporting tools: Arc Mission, which visualized mission-relevant federation data against publicly announced civilian launches~\cite{furlich2025civilian}; Arc Advisor, a natural-language interface over operational data and program documentation; and Arc Access, a permission-request and approval interface for bus access.

This paper is organized around the lessons from operating these tools over a year in a rapidly evolving environment. It makes three contributions. First, it states three observability gaps that emerge at federation scale and that single-tenant tooling does not close (Section~\ref{sec:gap}). Second, it grounds five lessons in incidents and observations drawn from building and operating the Suite's tools (Sections~\ref{sec:lesson1}--\ref{sec:lesson5}), with explicit qualification of which Arc Suite capabilities were operational, which were developmental, and which were demonstrated but never operationalized. Third, it identifies which patterns from the Welder's Arc experience transfer beyond the specific federation (Sections~\ref{sec:lesson1}--\ref{sec:lesson5}), offering them as input to the Arc Suite's continued development as a standalone platform, to comparable federated efforts in the SDA community, and, more broadly, to organizations assembling systems of systems on event-driven architectures.

\section{The Welder's Arc Federation}
\label{sec:background}

Welder's Arc was a federated space domain awareness experiment conducted at the SDA TAP Lab~\cite{sdataplab}. Its hypothesis was that a system of the scale required for resilient SDA could be \emph{assembled}, rather than procured, from a heterogeneous set of commercial and government-furnished services exchanging events over a shared, schema-governed Apache Kafka message bus. Inter-service contracts were expressed as required message-header fields, payload schemas, and topic-naming conventions developed collaboratively, a modular open systems approach (MOSA)~\cite{usc4401mosa} in which the interface, not the implementation, was the unit of integration.

The federation's work was organized into event-driven workflows (mission threads), each a chain of services spanning prediction, detection, characterization, and response for one class of space event---launch, maneuver, reentry, and others---with individual services often contributing to several workflows; launch was the most fully integrated.

Performer organizations entered through the lab's \emph{Apollo Accelerator}, a voluntary three-month technology accelerator that ran nine cohorts between October 2023 and March 2026~\cite{sdataplab}. Each cohort admitted commercial, academic, and government participants to a shared sandbox of data feeds, common services, a managed development environment, and hosting infrastructure. Participants retained ownership of their implementations, deployment cadence, and internal data models, exchanging only what the shared schemas required. Cumulatively, on the order of one hundred organizations contributed services across the nine cohorts, publishing to roughly 150 non-heartbeat topics; because participation turned over with the cohort cadence, the population active at any given time was smaller.

The federation was exercised and evaluated against live external stimuli, drawn primarily from the cadence of publicly announced civilian launches, which provided unscripted, time-bounded events suitable for end-to-end evaluation. Launches exercised both the launch workflow and the reentry workflow. Contributing organizations convened jointly for a handful of hands-on exercises timed to real launches, monitoring their systems' automatic outputs in real time and triggering outputs manually where automation had not yet fired, so that the resulting message chain could propagate through the rest of the workflow~\cite{furlich2025civilian}. Synthetic stimuli---an artificial detection or prediction message injected manually or through \emph{Arc Sim}, the Suite's synthetic-message injector---complemented the live cadence between real events, letting evaluators trigger a specific event of interest and observe the resulting message chain propagate through the federation's workflows and integrations. The remaining workflows were only partially developed by the end of the experiment; their service providers tested individual services rather than end-to-end chains. Cohort demonstrations at roughly three-month intervals served as the principal evaluation milestones and as the primary forum for communicating progress and status to government and industry stakeholders.

Welder's Arc development was concluded at the end of the ninth Apollo Accelerator cohort in March 2026. The Arc Suite tools were built incrementally, module by module from mid-2025 through the end of the experiment, in response to stakeholder feedback; they therefore operated against Cohorts 7--9 rather than the full nine-cohort program. None remains in production against the original federation, and the retrospective framing of this paper reflects that.

\section{Three Observability Gaps at Federation Scale}
\label{sec:gap}

Most distributed-systems observability tools were built for microservice systems inside a single company---Google's Dapper, Facebook's Canopy, and their academic descendants~\cite{sigelman2010dapper,kaldor2017canopy,mace2018pivot}. They work because one organization owns every service on the causal path: it can add tracing code to each service, enforce a common convention for passing trace identifiers between services, and coordinate deployment schedules and code review across the whole system. A federated system removes all three of those conditions. The departure is stated here as three gaps.

\emph{Gap 1: Cross-vendor attribution}---When a downstream failure is observed, a single-tenant trace tool~\cite{sigelman2010dapper,kaldor2017canopy,mace2018pivot} attributes it by inspecting in-process instrumentation under the operator's control. In a federation, no single organization controls the instrumentation of all services on the causal path; vendors expose only what the message-bus contract requires. Attribution must therefore be reconstructed from contract-mandated header fields, and the contract itself must be a federation-level abstraction rather than a convention internal to one deployment---the role W3C Trace Context~\cite{w3cTraceContext2021} and its widely adopted OpenTelemetry implementation~\cite{young2024otel} play for web services. Work on tracing without application modification~\cite{ashok2024traceweaver,barham2004magpie} and on retroactive trace materialization~\cite{zhang2023hindsight} addresses related problems in single-tenant settings; the federated setting generalizes them.

A second dimension of cross-vendor attribution is semantic rather than causal: multiple independent services can produce messages about the same real-world event without knowing the others have done so---as when a launch is predicted from satellite imagery by one service, from social-media chatter by another, and detected from ionospheric signatures by a third.

The Welder's Arc contract allowed each message to carry an event identifier to group these into one event thread, but each vendor decided independently whether an incoming message referred to an already-declared event or a new one. Standard fusion techniques~\cite{mahler2007pmf} assume a jointly designed association scheme; in a federation-by-contract no participant was positioned to impose one.

Later cohorts responded with dedicated stateful fusion services that consumed upstream indicators, produced fused messages carrying a shared event identifier, and republished corrections with the same identifier as new evidence arrived. Fusion in a federation proved harder than fusion within one system. Some upstream providers already fused internally---across phenomenologies, or across multiple sensors of the same phenomenology---so an independent fusion service had to understand what each input already contained to avoid counting the same evidence twice, with only the message contract to go on. The design also left open what should happen if two organizations fused within the same workflow: their fused outputs would compete, and downstream consumers would have to choose between them or fuse the fusions. Solving a federation-level problem by introducing a new service class is a general pattern in federated-by-contract systems: each solution creates a new observability surface for the substrate to track---here, the completeness, freshness, and correction behavior of the fusion services themselves, and their dependence on what upstream services had already combined.

\emph{Gap 2: Architecture-model drift}---Federations evolve incrementally: services are onboarded, deprecated, repointed at new topics, and reassigned across subsystems on cohort-driven cadences~\cite{furlich2024killchain}. The architectural model of record---the inventory of requirements, services, topics, and their relations---is conventionally captured at fixed checkpoints in spreadsheets and forms, then re-captured at the next checkpoint. The gap between captures admits the drift repeatedly diagnosed in the digital-engineering literature~\cite{papavasiliou2024sosgov,xames2025debarriers}, but in an active federation the gap is measured in days, not quarters: a service onboarded at week one and repointed at week two is mis-described by any artifact captured at week zero.

\emph{Gap 3: Transient operational data}---Event-streaming substrates retain messages for a finite window---days to weeks. Federation-health questions are time-extended: has service $X$ produced consistently over 30 days; is subsystem $A$'s conformance degrading week over week; which decisions in the last exercise were causally upstream of a missed tasking; did any service last fortnight capture a real-world event? Answering them requires persistent extraction of structured features from transient traffic---a need articulated for supply chains by NIST IR~8536~\cite{nist2025ir8536} and for SDA data pedigree by Schultz et~al.~\cite{schultz2024pedigree}---and the persistent record must be retrievable both structurally (along causal edges) and by free-text content.

The five lessons that follow are the operational responses to these gaps: Lesson~1 (Arc Twin) to Gap~2; Lesson~2 (Arc Compliance) to Gap~1 and Gap~3 as they concern producer conformance; Lesson~3 (Arc Tracer and Arc Monitor) to Gap~3 as it concerns causality and content retrieval; Lesson~4, which cuts across all tools and concerns the difference between building a capability and operationalizing it; and Lesson~5, which identifies a further gap not visible at the start of the experiment---the absence of a shared orchestration substrate that would let vendors delegate state maintenance, wait-and-join semantics, and fallback behavior---and describes the retrospective response (Arc Orchestrator, developed after Welder's Arc concluded). Table~\ref{tab:lessons} summarizes the lessons, the tools behind them, and their status.

\begin{table*}[t]
\centering
\caption{Summary of lessons, the gaps they address, the tools involved, their status during the experiment, and their transferability.}
\label{tab:lessons}
\small
\renewcommand{\arraystretch}{1.15}
\begin{tabularx}{\textwidth}{@{}>{\raggedright\arraybackslash}p{1.35in}
                              >{\raggedright\arraybackslash}p{0.7in}
                              >{\raggedright\arraybackslash}p{0.95in}
                              >{\raggedright\arraybackslash}X
                              >{\raggedright\arraybackslash}p{1.5in}@{}}
\toprule
\textbf{Lesson} & \textbf{Gap} & \textbf{Tool(s)} & \textbf{Status during experiment} & \textbf{Transferability} \\
\midrule[0.3pt]\addlinespace[3pt]
1. Make the model of record executable & Gap~2 & Arc Twin & Operational as a consulted reference; self-service editing designed but not built; declared and observed models not reconciled & Principle transfers; maintenance depends on contributor churn \\
\midrule
2. Monitor conformance continuously & Gaps~1, 3 & Arc Compliance & Heartbeat, Mode~0/1, and header-error tracking operational; grading rubric developmental; Mode~2 partial & Transfers cleanly; rates comparable only under a stable contract \\
\midrule
3. Persist the record; retrieve it two ways & Gaps~1, 3 & Arc Tracer, Arc Monitor & Operational and in routine use & Transfers cleanly; plan both retrieval modes together \\
\midrule
4. Technical availability is not operational use & All & Arc Advisor, Arc Access, Arc Twin editing & Advisor demonstrated only; Access built but not adopted; Twin editing not built & Transfers as a design discipline \\
\midrule
5. Provide a shared orchestration substrate & Identified during experiment & Arc Orchestrator & Absent during the experiment; built afterward & Transfers, at the cost of some vendor autonomy \\
\bottomrule
\end{tabularx}
\end{table*}

\section{Lesson 1: Make the Model of Record Executable (Arc Twin)}
\label{sec:lesson1}

\emph{An architectural model of record retains authority only if participants update it as a routine consequence of operating; a model that must be re-captured at checkpoints is stale before the next checkpoint arrives.}

Two models of record in fact coexisted in the federation. Arc Twin held the declared model---requirements, ownership, intended workflow membership---maintained by human entry. Arc Compliance and Arc Tracer together constituted an observed model, derived from bus traffic: which services were alive and conformant, and which services were in fact exchanging messages with which (Sections~\ref{sec:lesson2} and~\ref{sec:lesson3}). The declared model could drift; the observed model could not drift, though it was only as complete as producers' adherence to the header contract. The two were never reconciled during the experiment.

Access to Arc Twin was restricted to a small group of people. A per-organization editing surface with role-based access control was planned but not built, so vendors did not curate their own entries. In practice, the model was updated through mid-point and end-of-cohort checkpoint forms filled out by contributing organizations, and through ad-hoc administrator entries by the author in response to informal reports of federation activity. Where relationships between entities were not explicitly captured in the forms, a text-based similarity extraction ran once per data-source update to infer them from entity descriptions; the inferred edges were persisted to Arc Twin's databases and rendered alongside the explicit ones, each tagged with a confidence level (high, medium, or low) so users could weigh them against explicit edges. The model's currency depended on the checkpoint cadence and administrator responsiveness rather than continuous per-organization curation.

\begin{figure*}[t]
\centering
\includegraphics[width=0.95\textwidth]{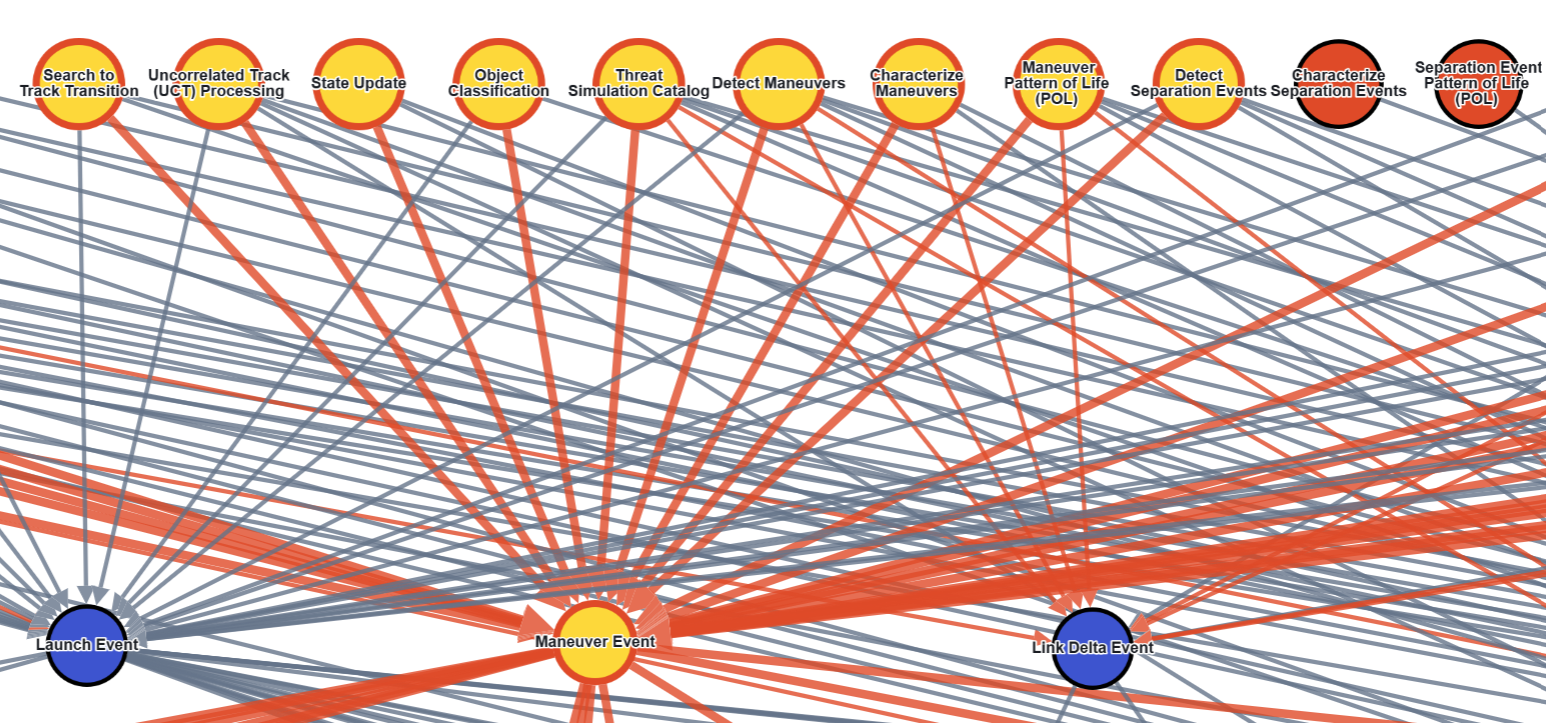}
\caption{Arc Twin flow-diagram view showing a selected projection across the federation model. Top-row nodes are problem statements/requirements (e.g., Uncorrelated Track Processing, Threat Simulation Catalog, Characterize Maneuvers, Detect Separation Events); bottom-row nodes are workflows (Launch Event, Maneuver Event, Link Delta Event). Highlighted (orange) edges show the sub-graph reachable from the selected Maneuver event node; gray edges show the remaining federation context.}
\label{fig:arc_twin_projection}
\end{figure*}

A dashboard layer rendered the model along three views: a flow diagram for layered exploration of requirement--workflow--subsystem--topic--service--company layers (Figure~\ref{fig:arc_twin_projection}); a traceability grid for requirements-to-services coverage and any other pair a user wanted to check; and key metrics cards surfacing unmapped requirements, service redundancies, and others. An onboarding page applied the same text-similarity matching to a prospective organization's technology description, suggesting the subsystems, workflows, and requirements it could serve and adjacent organizations already in the federation.

 Arc Twin drove no other tool during the experiment. In the Suite's current form, conformance grading reads organizations, solutions, and cohort membership directly from the twin's database, so the model of record is itself what the evaluation runs against.

Arc Twin occupied an underexplored corner of the literature on model-based systems engineering (MBSE) for systems of systems. Despite its name, Arc Twin was a digital thread rather than a digital twin in Grieves's sense---a virtual counterpart continuously updated from the system it mirrors~\cite{grieves2017dt}: it recorded how the federation was declared to be organized, not how it behaved. Existing aerospace digital threads target design-time engineering lifecycles or acquisition-portfolio lifecycles, not runtime federation state; runtime verification of federated composition remains an open problem. Arc Twin's runtime model of record is positioned against that gap. In practice it served as a reference that stakeholders consulted to answer who owned which service, which vendors addressed which requirements, and how workflows connected. It did not become the authoritative source of truth called for in the Department of Defense (DoD) digital-engineering strategy~\cite{dod2018de}, because the self-service editing that would have kept it current was never built (Section~\ref{sec:lesson4}).

\section{Lesson 2: Monitor Conformance Continuously (Arc Compliance)}
\label{sec:lesson2}

\emph{Under rapid federation evolution, continuous conformance monitoring dominates checkpoint-based testing: the same low-friction onboarding that makes evolution fast makes per-checkpoint test reports stale between checkpoints.}

\emph{Arc Compliance} implemented the lab-accepted Welder's Arc testing protocol, written by the author, as a continuously running federation health service---in effect, continuous test and evaluation (T\&E)~\cite{dodi500089} applied to a live federation rather than to a single system before fielding. Three automated test classes were operationally deployed during the experiment: a \emph{heartbeat test} (each service publishes a status message to a designated heartbeat topic at a minimum cadence); \emph{Mode~0} (a registered service's messages appear on the expected topic, passively within a recent window or actively in response to a synthetic trigger carrying a test marker, with the trigger's identifier appearing in the response's traceability section); and \emph{Mode~1} (the latest message validates against the published header schema and carries a non-empty payload, evaluated passively and actively). Distinct variants applied to services of different dependency and state profiles; the protocol document specifies them in full. Alongside the tests, Arc Compliance logged per-header validation errors and surfaced them, together with the Mode~0 and Mode~1 outcomes and heartbeat state, on a dashboard, and the author shared per-service mitigation guidance with each organization. Manual dimensions---deployment status, automation maturity, attendance, mission alignment, collaboration, and any blockers---were captured from mid-point and end-of-cohort checks and from weekly meetings. Mode~2 (functional and performance benchmarking) was partially exercised: a small number of vendors emitted performance metrics over the bus on their own service-level metrics topics, which Arc Compliance ingested and, for state-estimation services, visualized as benchmark comparisons during the final cohorts. Automated functional testing by a vendor-neutral third party was planned but not implemented by the end of the experiment. Producer identity was resolved against an application registry that was introduced in the final cohorts, recording each service's unique name, subsystem, and point of contact; the author entered services into it, and Arc Compliance pulled it to flag any message whose declared service name did not resolve to a registry entry.

\begin{figure*}[t]
\centering
\includegraphics[width=0.95\textwidth]{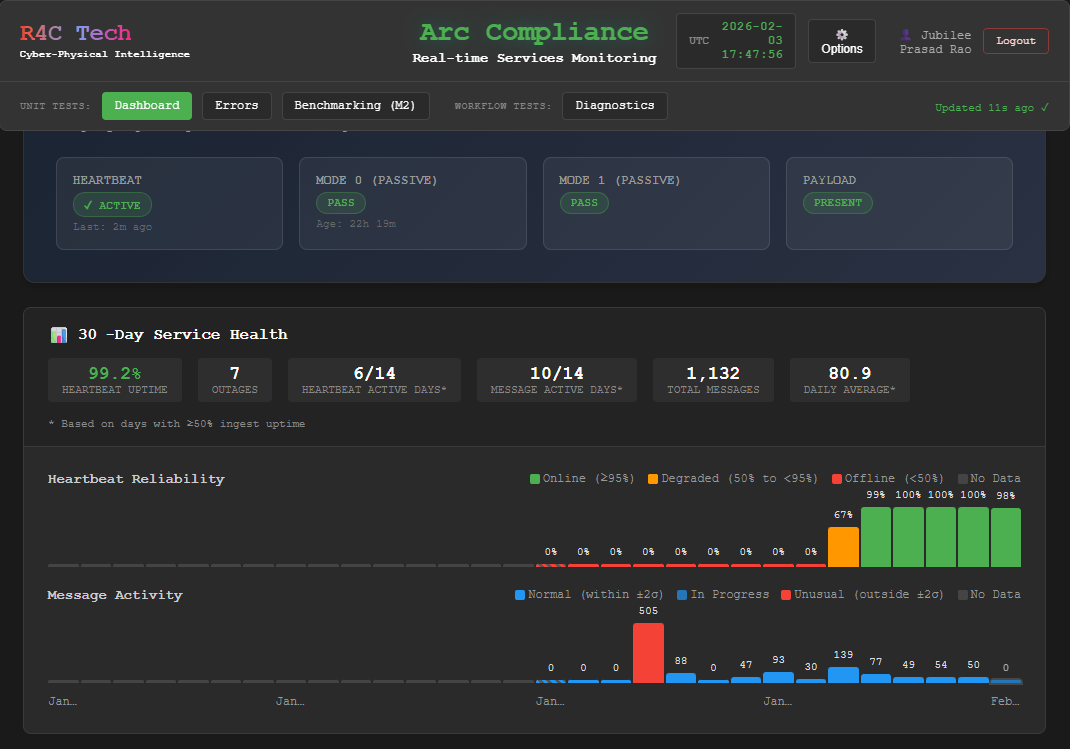}
\caption{Partial view of an Arc Compliance service page showing heartbeat and message-activity status. The red bar marks a day on which the service's message count departed sharply from its own historical mean.}
\label{fig:arc_compliance_ss}
\end{figure*}

Two processes ran the service: a backend Kafka consumer validated every incoming header, updated per-topic conformance state, recorded heartbeat receipts, and logged header errors with fix guidance; and a dashboard rendered the automated scorecards and surfaced active errors with the changes needed to clear them (Fig.~\ref{fig:arc_compliance_ss}). Federation-wide message analytics---daily and monthly volumes by subsystem, message size distribution---appeared on the same dashboard. The conformance signal was used routinely through the last few cohorts; a grading rubric that rolls signals into service-level grades and bands remained under active development at end of Cohort~9. Header-error tracking is where the principle earned its keep: errors, including intermittent ones, accumulated per service and per header field, which made them addressable individually rather than as an aggregate pass or fail. The following incident from the operational record illustrates the remediation loop that resulted.

\begin{casebox}
\textbf{Case: the screenshot remediation loop.} The testing protocol and schemas were made available to the cohort participants. In parallel, the screen captures of each service's health page, along with any error mitigation guidance, were shared with the corresponding organizations; many vendors responded by clearing the errors and requesting updated captures as confirmation.

The result was a noticeable improvement in heartbeat, Mode 0, and Mode 1 passing rates within a couple of weeks of sharing them.

\end{casebox}

Arc Compliance combined two evaluation modes that runtime-verification research typically treats separately~\cite{mahe2024offlineRV}: passive evaluation consumed messages from the bus as they were produced and persisted each validation outcome to its own store. Active tests injected synthetic triggers and validated any response message with errors stored in a different table. The contract lived in the testing protocol, and Arc Compliance was the runtime check that the bus actually complied with it.

\emph{On transferability}---Continuous monitoring transfers cleanly: drift became visible at a granularity vendors could act on and could be automatically emailed to service providers. Compliance rates are not comparable across cohorts, because the contract they were measured against changed as header fields and payload schemas were revised. The same registry check is a security control as well as a conformance one: an unregistered producer may be misconfigured or unauthorized, and a substrate that sees every message is itself a high-value asset whose access must be governed accordingly.

\section{Lesson 3: Persist the Record; Retrieve It Two Ways (Arc Tracer and Arc Monitor)}
\label{sec:lesson3}

\emph{A federation's persistent operational record must be queryable along two dimensions over the same retention window: structurally, along causal chain edges, and by free-text content. Neither retrieval mode substitutes for the other, and they serve distinct use cases.}

The substrate for both retrieval modes was \emph{Arc Ingest}, the Kafka-consumer pipeline that persisted raw messages and heartbeat records. \emph{Arc Sim}, its counterpart, injected synthetic messages to exercise specific trigger--response pathways between live-stimulus events. Neither is architecturally novel; both were prerequisites for everything in this section.

\begin{figure*}[t]
\centering
\includegraphics[width=0.95\textwidth]{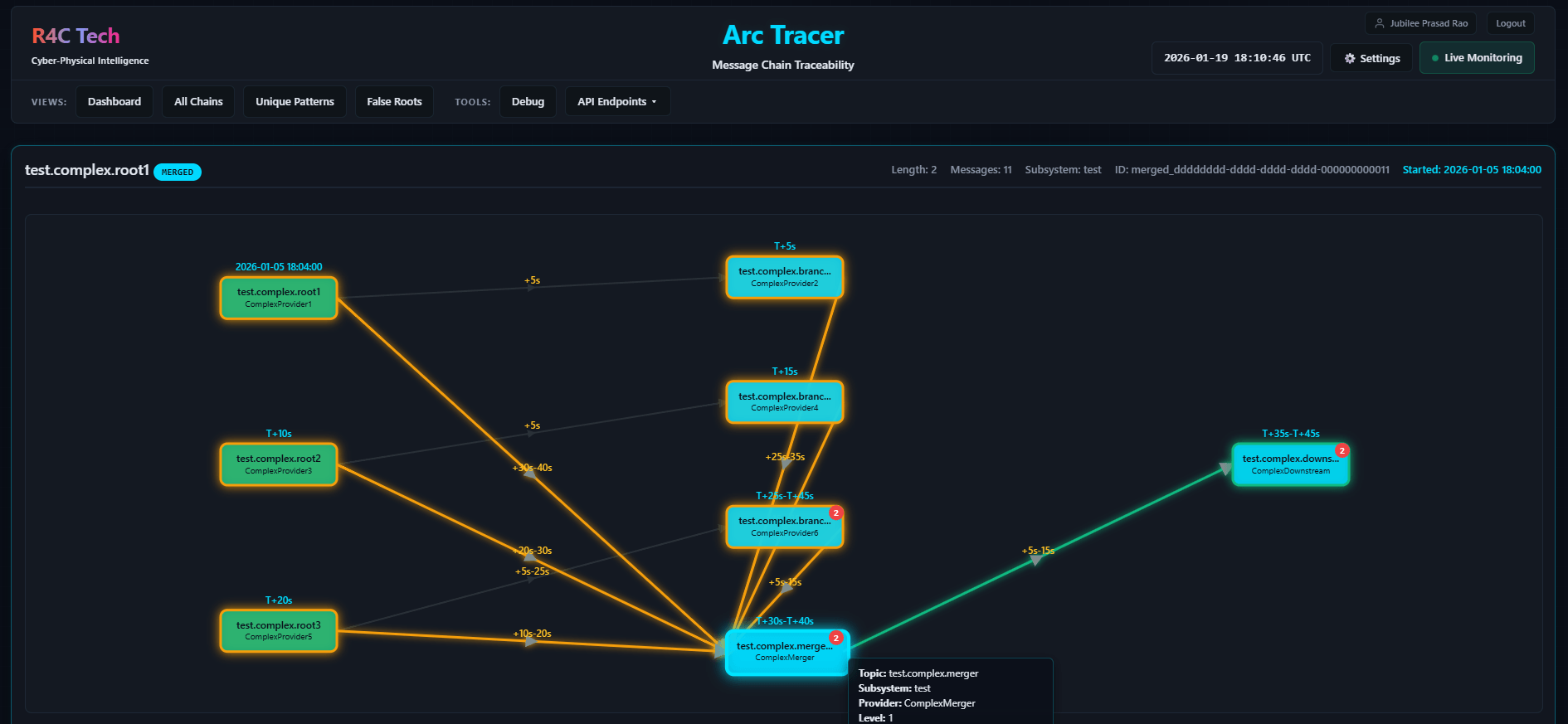}
\caption{Example chain reconstructed by Arc Tracer from the parent references in message headers, using test messages published on the bus.}
\label{fig:arc_tracer_ss}
\end{figure*}

\emph{Arc Tracer} reconstructed causal decision chains from the contract-mandated traceability field in every message header, in which each producer names the parent messages (by topic and identifier) it consumed in generating the current message---a federation-level instance of the header-propagated causal-identifier pattern~\cite{w3cTraceContext2021}. A worker process traversed the message archive over a selectable window, assembled chains rooted at messages with no parent references, flagged false roots whose claimed parents were absent or fell outside the window, and pre-computed each chain in three visualization groupings for display in a web interface (Figure~\ref{fig:arc_tracer_ss}). Arc Tracer also reported on the traceability contract itself: the share of messages carrying parent references at all, the share of those whose parents could be found, the number of false-root chains, and the orphaned messages that named parents but joined no chain, with a debugging view explaining why a given message failed to link. These measures showed how far the federation actually was from the end-to-end traceability its contract required. The resulting chain record served as the federation's provenance and lineage record for the live battle-management setting, in the role of NIST IR~8536's traceability chain~\cite{nist2025ir8536}, of SDA data-pedigree tracking~\cite{schultz2024pedigree}, and of the general provenance model formalized in W3C PROV~\cite{w3cprovdm2013}.

\emph{Arc Monitor} answered the complementary question---\emph{which messages in the last $N$ days contain this string, identifier, or fragment?}---as a full-text search over the retained message record, with topic, service-name, and time-window filters and highlighting of matched terms and timestamps for time-localized scanning.

Arc Tracer was used to verify workflow integration and status, and Arc Monitor to search the archive for specific real-world events and how services responded to them. Neither tool sufficed alone.

\begin{casebox}
\textbf{Case: the parent with hundreds of children.} In one of the cohorts, Arc Tracer's chain view showed a single upstream message in the launch workflow with hundreds of child messages from one service, where the workflow called for one. Neither the service's heartbeat nor its header validation would have flagged the problem; it was visible only as an implausible fan-out in the reconstructed chain. The provider traced it to a loop in its processing logic that re-published its output on each pass and, over a couple of iterations of fixes---each checked against a fresh chain in Arc Tracer---brought the service back to one output per trigger. Incidents of this kind led to adding daily message-count anomaly flags to Arc Compliance's message activity plot, which mark days on which a service's output departs sharply from its own recent mean, a simple form of baseline-relative fault detection~\cite{prasadrao2023fdi}; a more sophisticated detector was prototyped but not integrated.
\end{casebox}

The incident that opens this paper is the structural view's other exhibit. When downstream responses were not arriving within the expected window, downstream vendors needed to know where in the chain the time was going, so Arc Tracer was extended to label each inter-service link with its lag and each message with its elapsed time since the chain's root, showing a range when similar chains were grouped. Those labels located the multi-minute duty-cycle stalls that no per-service monitor could see.

Arc Tracer belongs to the post-hoc trace-reconstruction tradition---Magpie extracted requests from event streams without instrumentation~\cite{barham2004magpie}, and Hindsight materialized traces retroactively from recorded breadcrumbs~\cite{zhang2023hindsight}---rather than the in-band span-collection tradition of Dapper and its descendants~\cite{sigelman2010dapper}. Unlike Hindsight, which requires services to record breadcrumbs, Arc Tracer exploited parent-identifier headers the federation's services were already contractually required to emit; no instrumentation under federation control was added. A parallel effort at the lab, Space Protocol's traceX~\cite{pratti2025traceability,furlich2025civilian}, recorded the same parent references in a blockchain-backed store for end-to-end auditing; Arc Tracer instead reconstructed chains post hoc from the persisted message archive, prioritizing diagnosis and decision-chain inspection over tamper-evident provenance.

\emph{On transferability}---The dual-retrieval principle transfers cleanly: a decision audit trail should be reconstructed from retained event traffic rather than per-service spans---for vendor neutrality and for survival of service decommissioning---and the same record should be searchable by content for vendor self-service. The two capabilities warrant being planned together, over the same retention window, because users routinely needed both: content search to find the messages about an event, and the chain view to see what caused them and what they triggered.

\section{Lesson 4: Technical Availability Is Not Operational Use}
\label{sec:lesson4}

\emph{The work that converts a working capability into a routinely used one---authorization, training, data-source curation, tuning against real user questions---is not a follow-on activity. It is a co-equal scoping concern with the capability itself, and capabilities that ship without it tend to remain demonstrations regardless of how robustly they function.}

Three of the Suite's capabilities settled into routine use: the Arc Compliance dashboard and service specific pages, Arc Monitor's search, and Arc Tracer's chains view. 

Each came with the working routine its users needed: for Arc Compliance, mitigation guidance attached to every error and regular outreach that brought vendors back to clear them; for Arc Tracer, its use by the testing team to verify workflow integration during exercises and demonstrations; and for Arc Monitor, its use to look up specific real-world events and how services responded. Three capabilities did not make that transition—one designed but never built, and two that worked technically but were never adopted—and are reported below.

\emph{Arc Twin's per-organization editing surface} was scoped and never built. Access to the model remained restricted to a small group of people, and every change routed through the administrator (Section~\ref{sec:lesson1}).

\emph{Arc Advisor}, a natural-language query interface over the Suite's persistent state and the lab's reference documentation, combined a locally hosted small language model with a vector store indexed against the testing protocol, Suite documentation, and lab reference material, and could dispatch grounded queries against the live Suite databases. It was demonstrated to lab leadership and federation participants on multiple occasions and remained continuously available---but was not opened to the full participant population, and so was never exposed to the routine questions that would have driven its retrieval-corpus and grounding tuning. The capability was evaluated only in demonstrations.

\emph{Arc Access}, an interface through which organizations could request topic-level read/write bus permissions where an administrator could review and either approve or reject them, was built and demonstrated, but it was never connected to an authorization system and was not adopted.

The missing work differed---an editing interface and authorization model for Arc Twin, broker integration and process adoption for Arc Access, credentialing and user-trust establishment for Arc Advisor---but the pattern is the same. The tools that were used regularly had their operationalization built and exercised alongside the technical capability; the ones that remained demonstrations did not. The same holds for the agentic decision-support systems now being explored for SDA~\cite{courey2025agenticsda}. For agentic AI, observability is accountability: the provenance chains and conformance history described here are the audit trail that the NIST AI Risk Management Framework~\cite{nist2023airmf} calls for, while keeping a human on the loop.

Lessons~1--3 show that much of the auditable record such systems would draw on can be built in a federation; Arc Advisor shows that a working natural-language layer over that record delivers value only if users are given access, trained, and supplied with the questions that drive its tuning. Operationalization---access, training, data coverage, tuning against the questions real populations ask---warrants first-class design discipline, on the same footing as architectural decomposition and contract definition.

\section{Lesson 5: Federation-by-Contract Without Orchestration Duplicates Integration Logic Across Vendors}
\label{sec:lesson5}

\emph{A federation-by-contract without a shared orchestration substrate forces every vendor to re-implement the same integration concerns---state, join semantics, timeouts, fallbacks, test-mode handling, and stand-ins for upstream services not yet deployed---and the federation's end-to-end reliability collapses to that of the least mature integration.}

The federation-by-contract pattern preserves vendor autonomy over programming language, codebase, and deployment at the price of leaving each contributing service to independently solve a shared set of integration concerns. Every vendor in Welder's Arc had to work out, from scratch or by convention, its own answer to the same recurring questions: where its service fit in a workflow whose design was still changing; which messages had been consumed and what state they contributed to; how to wait for multiple upstream messages or external triggers before publishing a response (join semantics with per-input wait windows); what to do when a required input did not arrive within its window (timeout policy and fallback behavior); how to test a service whose upstream producers were not yet deployed or not yet reliable; how to tell an active test aimed at the service alone from a workflow-level test meant to propagate downstream, and carry the right test marker into its outputs; how to persist accumulated state across restarts; and how to degrade gracefully when a dependency was slow, unavailable, or returning malformed payloads.

The observed cost of this duplication was not code volume---a bus-consumer loop is small---but uneven reliability. The federation drew, cumulatively across nine cohorts, roughly one hundred organizations at different levels of maturity in event-driven systems, and each landed on its own point in the design space for join semantics, timeouts, and fallbacks. The incidents reported earlier are instances of that spread: a service that polled the bus on a multi-minute duty cycle stalled chains that otherwise would have completed in seconds (Section~\ref{sec:intro}); a service whose processing loop re-published its output flooded its workflow with hundreds of messages per trigger (Section~\ref{sec:lesson3}); and organizations that needed fused inputs each built their own fusion logic (Section~\ref{sec:gap}). End-to-end, a workflow was only as reliable as its least mature integration.

Any federation-by-contract of nontrivial size will therefore re-invent orchestration in as many ways as it has vendors, unless the federation authority provides a shared orchestrator. The capability missing during Welder's Arc is a workflow-level orchestrator that sequences multi-vendor service calls in dependency order; stands in simulated services for those not yet integrated, so that a workflow can be executed and tested end-to-end before every participant is ready; treats a required input that exceeds its wait window as missing rather than as a stall; records execution status per step for comparison against expected behavior; and drives both simulated and live execution from a single workflow definition. The trade-off is real: a shared orchestrator moves control over sequencing and timeouts from vendors to the federation authority, narrowing the autonomy the pattern was chosen to preserve, so it should own only the cross-vendor concerns and leave each service's internals to its vendor. This capability is now provided by \emph{Arc Orchestrator}, built after Welder's Arc concluded and integrated into the Suite alongside the observability tools described here. It has been exercised against simulated services and a small number of real ones; its behavior and constraints with services that depend on external data providers---their outages, rate limits, and fallbacks---have not yet been tested extensively.

\section{Adjacent Architectures, Applicability, and Limitations}
\label{sec:limits}

\emph{Adjacent Architectures:} Other federated SDA and adjacent architectures have approached the same problem with different emphases. The Raft Data Fabric~\cite{morgan2023raft} focuses on orchestrated transform pipelines, with observability addressed at the deployment level rather than through a federation-wide contract. A JHU/APL digital engineering effort for space command and control~\cite{jhuapl2025spacesecurity} pursues a curated MBSE and digital-twin approach, in contrast to the open multi-vendor cohort model. Federated satellite systems~\cite{golkar2015fss,lluch2015fssdesign}, in which independently owned spacecraft trade spare resources through agreed protocols, use \emph{federation} in the same sense: participants that remain operationally and managerially independent while depending on one another through a shared contract. That literature has concentrated on architecture, mission design, and business case; the cross-owner attribution and causal-reconstruction problems described here would recur in an operational satellite federation. 

A future federation like Welder's Arc could substitute open specifications---AsyncAPI, CloudEvents, OpenLineage, OpenTelemetry~\cite{young2024otel}, and W3C Trace Context~\cite{w3cTraceContext2021}---for the custom contract. Arc Tracer depends only on event identity and causal linkage, which these specifications supply; Arc Compliance's checks would need to be re-expressed against the adopted schema. Security frameworks for SDA data exchange~\cite{allington2023secure} address integrity in transit, complementary to the conformance-and-causality dimension addressed here.

\emph{Applicability Beyond Welder's Arc:} Welder's Arc was an unusually extreme case of commercial integration: the stitching of independently developed services became an evolving reference architecture, rather than commercial capabilities integrating into a predefined one. Most programs follow the latter pattern---a reference architecture with defined interfaces, populated by commercial capabilities acquired through vehicles such as Commercial Solutions Openings and other transaction agreements, under modular open systems requirements~\cite{usc4401mosa}. The lessons carry over to that setting with less churn but the same structure: the reference architecture's interface definitions become the contract that conformance monitoring checks, a registry still anchors attribution across vendors, and causal reconstruction still spans organizational boundaries that no single vendor's instrumentation covers. A settled reference architecture also makes the declared model more stable, and easier to reconcile continuously with the observed one.

Current programs show that pattern at scale. Joint all-domain command and control (JADC2) and coalition command and control (C2) integration~\cite{mitre2021c2allDomain,mitre2024coalitionAMD} present adjacent-mission instances of the problem; the Golden Dome command-and-control layer places the Department of Defense as lead integrator over a multi-vendor industry consortium~\cite{defensescoop2026goldendome}; and the Army's Next Generation Command and Control combines components from several vendors in a common data layer within a modular layered architecture~\cite{breakingdefense2026ngc2}. In space, the Space Data Network seeks to validate multi-vendor integration against standardized physical, electrical, and data interfaces so that new commercial providers can be onboarded without custom redesign~\cite{ssc2026sdn}---the same onboarding and conformance problem at the transport layer. These programs face, in varying combinations, the cross-vendor attribution, conformance, and causal-reconstruction problems of Section~\ref{sec:gap}, with a reference architecture supplying the stable contract that Welder's Arc had to evolve cohort by cohort. Space Force battle management programs acquired through Commercial Solutions Openings now list platform observability and health monitoring, integration services, and automated incident response among their mission-support needs~\cite{ssc2026kronosaoi4}.

\emph{Limitations:} Several limitations bound the findings. The author designed and operated the Suite, so the retrospective carries an implementer's perspective without independent evaluation. The findings are primarily qualitative, drawn from incidents and observations during the Suite's operational period; the few figures reported describe the federation's scale or come from before-and-after observations, so no longitudinal trends or controlled comparisons can be established. There is no counterfactual federation without the Suite against which to measure effect sizes. Part of the operational period followed the final cohort, and the underlying operational data cannot be released.

\section{Conclusion}
\label{sec:conclusion}

The paper reports roughly one year of operating observability and digital-thread tooling for the Welder's Arc federated space domain awareness experiment, organized as five lessons drawn from incidents and observations across the cohorts the tooling operated against.

First, two models of record coexisted and diverged. The declared model---requirements, ownership, and intended workflow membership, maintained through checkpoint forms and administrator entry---served as a useful reference but went stale between captures, because the per-organization curation surface that would have kept it current was scoped and never built. The observed model---service liveness and conformance from Arc Compliance, and realized service-to-service connectivity from Arc Tracer's reconstructed chains---could not drift, because it was derived from the traffic itself---though bounded by contract compliance, since missing or malformed traceability headers and service names leave the observed model incomplete rather than stale. Declared data stays necessary for ownership and intent, which traffic cannot supply; the lesson is that it must be curated by the organizations that own it and continuously checked against what the bus shows. Second, continuous conformance monitoring of every producer against the application registry surfaced drift at actionable granularity; providing vendors service error feedback noticeably increased compliance rates. Third, a persistent record retrievable both along causal edges and by content resolved incidents that neither retrieval mode could resolve alone---including systematic multi-minute stalls invisible to per-service monitors. Fourth, of three capabilities that never moved from demonstration to routine use, one was never built and two worked but were never opened to users or connected to the processes they were meant to serve; operationalization is a co-equal scoping concern, not a follow-on activity. Fifth, a federation defined by contract alone, with no shared orchestration substrate, re-invents integration logic vendor by vendor and degrades end-to-end reliability to that of the least mature integration.

The tooling behind these lessons was built incrementally against a live federation, and the lessons themselves should transfer to any organization assembling a system of systems on an event-driven architecture, including those building the auditable, provenance-preserving foundation that agentic decision support will require. Further work should evaluate, against a live multi-vendor deployment, the orchestration substrate; the reconciliation of Arc Twin's declared model with the observed model built by Arc Compliance, Arc Tracer, and Arc Monitor; and the extension of Arc Compliance's continuous test and evaluation from conformance to performance benchmarking, building on the state-estimation benchmarking efforts.

\acknowledgements

The author thanks the participants of the Welder's Arc experiment at the SDA TAP Lab, whose engagement made these operational findings possible.

The views, opinions, and conclusions expressed in this paper are solely those of the author and do not necessarily reflect the views or policies of any government organization or of the organizations that participated in the Welder's Arc experiment.

\emph{Use of AI}---The author discloses that an artificial intelligence assistant (Anthropic Claude) was used in preparing this manuscript: for prose composition and structural editing throughout, and for literature search and citation formatting. All technical content, claims, citations, and interpretations were reviewed and verified by the author.

\emph{Conflict of interest}---The author is the founder of R4C Tech, LLC, which developed the Arc Suite described here. The Suite is being offered as a commercial platform, and the author therefore has a financial interest in its adoption. The author designed, built, and operated the tooling, and no independent party assessed it. The work reported here, conducted between mid-2025 and mid-2026, was not externally funded.

\bibliographystyle{IEEEtran}
\bibliography{references}

\thebiography

\begin{biographywithpic}
{Jubilee Prasad Rao, PhD}{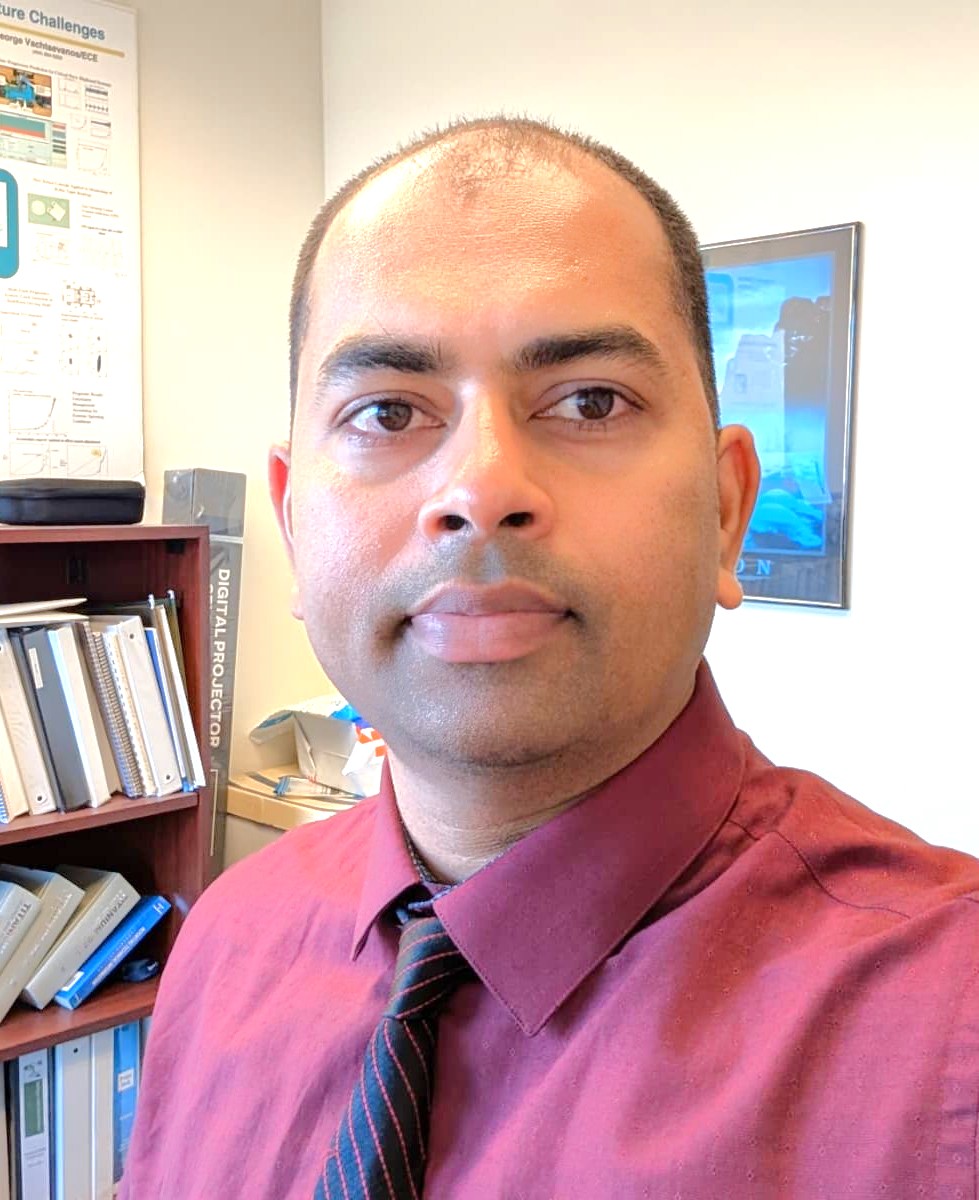}
is the CEO of R4C Tech, where he develops cyber-physical intelligence tools for space domain awareness and other critical applications. He received his Ph.D. in Mechanical and Aerospace Engineering from Rutgers University. He has led or supported federally funded research and development as Principal Investigator or lead engineer on NASA, U.S. Space Force, U.S. Air Force, Army, and Navy programs. He previously served as a subsystem lead at the U.S. Space Force SDA TAP Lab. At R4C Tech, he architected and built the Arc Suite observability and digital-thread tooling described in this paper. R4C Tech is a small business headquartered in Colorado.
\end{biographywithpic}

\end{document}